\pdfoutput=1
\documentclass[11pt,a4paper]{article}
\usepackage[utf8]{inputenc}
\usepackage[T1]{fontenc}
\usepackage[margin=1in]{geometry}
\usepackage{amsmath,amssymb,amsthm,mathtools}
\usepackage{booktabs,array,microtype}
\usepackage{tikz,pgfplots}
\usetikzlibrary{shapes.geometric}
\pgfplotsset{compat=1.18}
\usepackage{hyperref}
\hypersetup{hypertexnames=false,colorlinks=true,linkcolor=blue!60!black,citecolor=blue!60!black,urlcolor=blue!60!black,pdftitle={Exact Diamond-Norm Limits for Symmetry-Restricted Unitary and Mixed-Unitary Channels},pdfauthor={Ivan Kurganskiy}}

\theoremstyle{plain}
\newtheorem{theorem}{Theorem}[section]

\newtheorem{proposition}[theorem]{Proposition}

\DeclareMathOperator{\Tr}{Tr}
\DeclareMathOperator{\Herm}{Herm}
\DeclareMathOperator{\Span}{span}
\DeclareMathOperator{\diag}{diag}
\DeclareMathOperator{\Spec}{Spec}
\DeclareMathOperator{\conv}{conv}
\DeclareMathOperator{\id}{id}

\title{\textbf{Exact Diamond-Norm Limits for Symmetry-Restricted Unitary and Mixed-Unitary Channels}}
\author{Ivan Kurganskiy\thanks{Independent Researcher. ORCID: \texttt{0009-0005-6084-0225}.}}
\date{}
\begin{document}
\maketitle
\begin{abstract}
Continuous and discrete conservation laws restrict which multipartite unitaries can be synthesized by few-body gates without ancillas, yet compactness of the reachable symmetric subgroup leaves the minimum operational channel error undetermined. For any $n$-qubit unitary $V = \bigoplus_{q=0}^n V_q$ conserving total $U(1)$ Hamming-weight charge, let $\chi(V) := \prod_{q=0}^n (\det V_q)^{(-1)^q} \in U(1)$ with principal phase $\Phi(V) = \operatorname{Arg}\chi(V) \in (-\pi, \pi]$. We prove that for every $n \ge 3$ and every (diagonal or non-diagonal) $U(1)$-conserving $V$, the minimum diamond-norm distance from $\mathcal{E}_V$ to multi-pulse $(n-1)$-local $U(1)$-conserving unitaries equals $2\sin(|\Phi(V)|/2^n)$, whereas equality fails at $n = 2$ on $V = i\mathrm{SWAP}$ ($\chi = +1$, distance $2$) and single-pulse evolutions have positive real codimension $T_n - 1 \ge 6$ inside $\ker\chi$. For classical mixtures of $(n-1)$-local parity- or $U(1)$-conserving unitaries, a phase-tilted sector-Bell dual witness proves our central optimal error formula: for $n \ge 3$ (and diagonal $V$ at $n = 2$), two-unitary chord mixing achieves the exact global mixed-unitary convex-hull minimum $2\sin(|\Phi(V)|/2^n)\sin((2\pi - |\Phi(V)|)/2^n)$ across all $\Phi(V) \in (-\pi, \pi]$, reducing to $2\sin^2(\pi/2^n)$ whenever $\chi(V) = -1$.
\end{abstract}

\section{Introduction}\label{sec:intro}

Without symmetry constraints, every multiqubit unitary operator admits an exact decomposition into two-qubit elementary gates~\cite{Barenco1995,Kitaev1997}, three-qubit gates such as Toffoli and Fredkin admit ancilla-free time-independent two-body generators~\cite{Innocenti2020}, and global multi-qubit interactions compile Clifford and multiply controlled operations at constant pulse depth~\cite{BravyiMaslovNam2022}. Once a continuous or discrete conservation law is imposed on every gate---as in particle-number-conserving quantum simulation, symmetry-resolved operator dynamics, superselection-rule protocols, or transversal fault-tolerant encodings~\cite{Bartlett2007RMP,EastinKnill2009,Tajima2018PRL,Murciano2024JPhysA,Paletta2025JPhysA,Ayeni2025PRA,Mitsuhashi2025PRA,Wiedmann2026JPhysA}---universality breaks down qualitatively: Marvian~\cite{Marvian2022,Marvian2024} and Marvian, Liu, and Hulse~\cite{Marvian2024PRL,Hulse2024} proved that $k$-local symmetric gates cannot generate all global symmetric unitaries without ancillas because relative determinant phases across charge sectors remain invariant under local symmetric evolutions. Because the reachable $(n-1)$-local symmetric Lie subgroup is compact and closed, target unitaries violating these sector-determinant constraints---such as the $n$-qubit multiply controlled phase gate $\mathrm{C}^{n-1}P(b) = \diag(1,\dots,1,e^{-ib})$ under $U(1)$ charge conservation---lie at some strictly positive distance from all $(n-1)$-local symmetric circuits~\cite{Marvian2022} (and a fortiori from all $2$-body and $k$-body symmetric circuits for $2 \le k \le n - 1$, coinciding directly with physical $2$-body interactions at $n = 3$). Compactness alone, however, is qualitative: it neither determines the exact minimum operational channel error in the diamond norm~\cite{Aharonov1998,Paulsen2002,Watrous2018} nor quantifies how much that fundamental error floor can be lowered by randomized unitary mixing~\cite{Wallman2016,Hastings2017,Campbell2017,Campbell2019,Akibue2024} or open-system Lindblad dissipation~\cite{Lindblad1976,BucaProsen2012,VanLuijk2024JPhysA,Hahn2025JPhysA}.

In symmetry-free gate synthesis, Hastings~\cite{Hastings2017} and Campbell~\cite{Campbell2017,Campbell2019}, together with randomized-compiling and probabilistic unitary-synthesis theorems~\cite{Wallman2016,Chen2023PRX,Akibue2024,WangZhao2026PRA}, demonstrated that convexly mixing under- and over-rotated unitary approximations converts coherent $O(\varepsilon)$ errors into incoherent $O(\varepsilon^2)$ diamond-norm errors. Specifically, Akibue, Kato, and Tani~\cite{Akibue2024} formulated optimal probabilistic synthesis over discrete candidate sets via semidefinite programming, while Hastings~\cite{Hastings2017} and Campbell~\cite{Campbell2017} established asymptotic quadratic suppression as $\varepsilon \to 0$. By contrast, optimizing over the continuous infinite-dimensional Lie subgroup of $(n-1)$-local parity- or $U(1)$-conserving $n$-qubit unitaries poses a non-asymptotic minimax problem at fixed $n$ and arbitrary macroscopic phase defect $\Phi(V) \in (-\pi, \pi]$, where standard untilted Bell witnesses fail to close the duality gap whenever $|\Phi(V)| \in (0, \pi)$.

The central result of this paper is the exact closed-form determination of the minimum ancilla-free diamond-norm approximation error for both coherent unitary synthesis and mixed-unitary completely positive trace-preserving (CPTP) channels across the entire $U(1)$-conserving group $G_Q := \prod_{q=0}^n U(\mathcal{H}_q)$ on $n$ qubits. Let $Q := \sum_{j=1}^n \frac{I_2 - Z_j}{2} = \bigoplus_{q=0}^n q\,\Pi_q$ denote total $U(1)$ Hamming-weight charge ($\dim\mathcal{H}_q = \binom{n}{q}$), and for any $V = \bigoplus_{q=0}^n V_q \in G_Q$ define Marvian's alternating sector-determinant invariant~\cite{Marvian2022}
\begin{equation}\label{eq:chi-def}
\chi(V) \;:=\; \prod_{q=0}^{n} \bigl(\det V_q\bigr)^{(-1)^q} \;\in\; U(1), \qquad \Phi(V) \;:=\; \operatorname{Arg}\chi(V) \;\in\; (-\pi, \pi].
\end{equation}
We prove that for every $n \ge 3$ and every (diagonal or non-diagonal) target $V \in G_Q$, the exact coherent unitary floor over $(n-1)$-local $U(1)$- or parity-conserving evolutions is $2\sin\bigl(\frac{|\Phi(V)|}{2^n}\bigr)$, whereas the exact global minimum over the closed mixed-unitary convex hull $\overline{\conv}\{\mathcal{E}_U : U \in \mathcal{G}_{\le n-1}^{U(1)}\}$ (and equally over $\overline{\conv}\{\mathcal{E}_U : U \in \mathcal{G}_{\le n-1}^{\mathrm{par}}\}$) is
\begin{equation}\label{eq:central-optimal-formula}
\min_{\Lambda \in \overline{\conv}\{\mathcal{E}_U : U \in \mathcal{G}_{\le n-1}^{U(1)}\}} \bigl\|\Lambda - \mathcal{E}_V\bigr\|_\diamond \;=\; 2\sin\!\left(\frac{|\Phi(V)|}{2^n}\right)\sin\!\left(\frac{2\pi - |\Phi(V)|}{2^n}\right).
\end{equation}
Equation~\eqref{eq:central-optimal-formula} unifies both scaling regimes in a single exact formula (Table~\ref{tab:comparison}, Figs.~\ref{fig:hierarchy} and~\ref{fig:codim}): at maximal phase defect $|\Phi(V)| = \pi$ (such as $\mathrm{C}^{n-1}Z$), mixed-unitary randomization squares the $2^{-n}$ scaling from $2\sin(\pi/2^n) \sim \pi/2^{n-1}$ down to $2\sin^2(\pi/2^n) \sim \pi^2/2^{2n-1}$, whereas at fixed $n$ and small target angles $|\Phi(V)| \ll \pi$, the coherent and mixed-unitary optima both scale linearly in $|\Phi(V)|$ with exact constant improvement factor $\sin(\pi/2^{n-1}) < 1$. Specifically:
\begin{enumerate}
    \item \emph{Exact multi-pulse unitary distance law and the $n = 2$ exchange breakdown (Section~\ref{sec:unitary}, Theorem~\ref{thm:chi-unitary}):} Every multi-pulse $(n-1)$-local parity- or $U(1)$-conserving unitary $U$ obeys $\|\mathcal{E}_U - \mathcal{E}_V\|_\diamond \ge 2\sin(|\Phi(V)|/2^n)$ for all $n \ge 2$ (providing an exact lower bound for all $k$-local symmetric circuits with $k \le n - 1$). For \emph{every} $n \ge 3$ and \emph{every} $V \in G_Q$, equality is attained over $\mathcal{G}_{\le n-1}^{U(1)}$, whereas at $n = 2$ ($k = 1$) equality breaks down on $V = i\mathrm{SWAP}$ ($\chi = +1$, exact distance $2$).
    \item \emph{Single-pulse stationary codimension, $k$-local Krawtchouk invariants, energy caps, and catalytic ancilla dilation (Section~\ref{sec:stationary}, Proposition~\ref{prop:extensions}):} Inside $\ker\chi$ ($n \ge 3$), single-pulse stationary evolutions $\exp(-i\mathcal{H}_{\le n-1}^Q)$ have positive real codimension $T_n - 1 \ge 6$ ($T_n = [x^0](1+x+x^{-1})^n$) and Haar measure zero; $k$-local $U(1)$ circuits obey $n - k$ Krawtchouk determinant laws; finite energy caps $\|H\|_{\mathrm{op}} \le E$ impose the competing bound $2\sin((b-2E)/2)$~\cite{Yang2022JPhysA} (attaining joint $(n-1)$-local optimality at $E = b/2$ via the spectrally centered Hamiltonian $H_*$); and one clean ancilla $|0\rangle_{\mathrm{anc}}$ yields zero error via $2$-local $U(1)$ gates~\cite{Marvian2022}.
    \item \emph{Exact all-phase mixed-unitary optimality via phase-tilted sector-Bell duality (Section~\ref{sec:cptp}, Theorems~\ref{thm:chord} and~\ref{thm:tilted-bell}):} Two-unitary asymmetric chord projection achieves Eq.~\eqref{eq:central-optimal-formula}, strictly outperforming real-axis Pauli-$Z^{\otimes n}$ dephasing for all $|\Phi(V)| \in (0, \pi)$, and our phase-tilted sector-Bell dual witness $R_\eta$ ($\eta = \frac{|\Phi(V)|-\pi}{2^{n-1}}$, $\|R_\eta\|_{\mathrm{op}} = 1$) proves global optimality across the entire closed mixed-unitary convex hull for every $\Phi(V) \in (-\pi, \pi]$.
\end{enumerate}
Strongly parity-symmetric $(n-1)$-local open-system GKSL semigroups ($\det\Phi_{+-}(T) \in (0, 1]$) and $1$-local diagonal Pauli-$Z$ rotations (diagonal $1$-local matchgates~\cite{TerhalDiVincenzo2002,Fukai2025JPhysA}, exact distance $2\cos(\pi/2n)$) are contrasted in Section~\ref{sec:gksl}, with technical proofs in Appendix~\ref{app:gksl}.

\section{Exact Multi-Pulse Unitary Distance Law and the \texorpdfstring{$n = 2$}{n = 2} Breakdown}\label{sec:unitary}

Let $\mathcal{H} = (\mathbb{C}^2)^{\otimes n}$ ($n \ge 2$, $D = 2^n$), let $\mathcal{H}_{\le k} \subseteq \Herm(\mathcal{H})$ denote Hermitian operators supported on Pauli strings of weight at most $k$, and let $\mathcal{H}_{\le k}^Q := \{H \in \mathcal{H}_{\le k} : [H, Q] = 0\}$. Let $\mathcal{G}_{\le k}^{U(1)} \subseteq G_Q$ denote the connected Lie subgroup generated by $\{\exp(-iH) : H \in \mathcal{H}_{\le k}^Q\}$, and relative to $\mathbb{Z}_2$ parity $Z^{\otimes n} = \bigoplus_{q=0}^n (-1)^q \Pi_q = I_{\mathcal{H}_+} \oplus (-I_{\mathcal{H}_-})$ ($M := 2^{n-1}$), let $\mathcal{G}_{\le n-1}^{\mathrm{par}}$ denote the subgroup generated by $(n-1)$-local parity-commuting Hamiltonians $[H(t), Z^{\otimes n}] = 0$. Clearly $\mathcal{G}_{\le n-1}^{U(1)} \subseteq \mathcal{G}_{\le n-1}^{\mathrm{par}}$, and for $V = \bigoplus_{q=0}^n V_q \in G_Q$ with $V_+ := \bigoplus_{q\text{ even}} V_q$ and $V_- := \bigoplus_{q\text{ odd}} V_q$, $\chi(V) = \det(V_+)/\det(V_-)$.

For any unitary $U \in U(D)$, let $\mathcal{E}_U(\rho) := U \rho U^\dagger$ denote the associated unitary channel. For any Hermiticity-preserving map $\Delta$, $\|\Delta\|_\diamond := \sup_{\rho} \|(\Delta \otimes \id_D)(\rho)\|_1$ over density operators $\rho$ on $\mathcal{H} \otimes \mathcal{H}$~\cite{Paulsen2002,Watrous2018,Pereira2021JPhysA}. For unitaries $U, V \in U(D)$ with $W := U V^\dagger$, unitary invariance yields~\cite[Ch.~3]{Watrous2018}
\begin{equation}\label{eq:watrous-poly}
\bigl\|\mathcal{E}_U - \mathcal{E}_V\bigr\|_\diamond \;=\; 2\sqrt{1 - \min_{z \in \conv(\Spec(W))} |z|^2},
\end{equation}
which equals $2$ if the shortest closed arc on $S^1$ covering $\Spec(W)$ has length $\Delta \ge \pi$, and $2\sin(\Delta/2)$ if $\Delta < \pi$.

\begin{theorem}[Unitary Multi-Pulse Distance Law and $n=2$ Breakdown]\label{thm:chi-unitary}
Let $V = \bigoplus_{q=0}^n V_q \in G_Q$ be any $U(1)$-conserving $n$-qubit unitary with $\Phi(V) = \operatorname{Arg}\chi(V) \in (-\pi, \pi]$.
\begin{enumerate}
    \item \emph{Universal parity and $U(1)$ lower bound ($n \ge 2$):} Every $U \in \mathcal{G}_{\le n-1}^{\mathrm{par}}$ satisfies $\det(U_+)/\det(U_-) = 1$ and
    \begin{equation}\label{eq:chi-lb}
    \bigl\|\mathcal{E}_U - \mathcal{E}_V\bigr\|_\diamond \;\ge\; 2\sin\!\left(\frac{|\operatorname{Arg}\chi(V)|}{2^n}\right).
    \end{equation}
    \item \emph{Exact multi-pulse attainability across all $V \in G_Q$ for $n \ge 3$:} Whenever $n \ge 3$, $\mathcal{G}_{\le n-1}^{U(1)} = \ker\chi := \{U \in G_Q : \chi(U) = 1\}$, and
    \begin{equation}\label{eq:chi-exact}
    \min_{U \in \mathcal{G}_{\le n-1}^{U(1)}} \bigl\|\mathcal{E}_U - \mathcal{E}_V\bigr\|_\diamond \;=\; \min_{U \in \mathcal{G}_{\le n-1}^{\mathrm{par}}} \bigl\|\mathcal{E}_U - \mathcal{E}_V\bigr\|_\diamond \;=\; 2\sin\!\left(\frac{|\operatorname{Arg}\chi(V)|}{2^n}\right).
    \end{equation}
    \item \emph{Breakdown at $n = 2$ ($k = 1$):} At $n = 2$, $\mathcal{G}_{\le 1}^{U(1)} = \{\exp(-i(\gamma I_4 + \alpha_1 Z_1 + \alpha_2 Z_2))\}$ is purely diagonal ($\dim_{\mathbb{R}} = 3 < 5 = \dim_{\mathbb{R}}\ker\chi$), and $V = i\mathrm{SWAP} \in G_Q$ satisfies $\chi(i\mathrm{SWAP}) = +1$ ($\Phi = 0$) yet $\min_{U \in \mathcal{G}_{\le 1}^{U(1)}} \|\mathcal{E}_U - \mathcal{E}_{i\mathrm{SWAP}}\|_\diamond = 2$.
\end{enumerate}
\end{theorem}

\begin{proof}
\emph{(1)} For $H(t) = H_+(t) \oplus H_-(t) \in \mathcal{H}_{\le n-1}$ commuting with $Z^{\otimes n}$, Pauli orthogonality gives $\Tr H_+(t) - \Tr H_-(t) = \Tr(Z^{\otimes n} H(t)) = 0$, so Liouville's formula yields $\det U_+ / \det U_- = 1$ for all $U \in \mathcal{G}_{\le n-1}^{\mathrm{par}}$. Setting $W := U V^\dagger = W_+ \oplus W_-$, $\det W_+ / \det W_- = \overline{\chi(V)} = e^{-i\Phi(V)}$. Let $\Delta \in [0, 2\pi]$ be the minimal covering arc length of $\Spec(W)$. If $\Delta \ge \pi$, Eq.~\eqref{eq:watrous-poly} gives $\|\mathcal{E}_U - \mathcal{E}_V\|_\diamond = 2 \ge 2\sin(|\Phi(V)|/2^n)$. If $\Delta < \pi$, centering the arc at $e^{-i\gamma}$ writes the $M = 2^{n-1}$ eigenvalues of $W_\pm$ as $e^{-i(\gamma + \delta^\pm_j)}$ with $|\delta^\pm_j| \le \Delta/2$ and $\sum_{j=1}^M(\delta^+_j - \delta^-_j) \equiv \Phi(V) \pmod{2\pi}$. Since $|\Phi(V)| \le \pi$, every representative of $\Phi(V) + 2\pi\mathbb{Z}$ has modulus at least $|\Phi(V)|$, so $|\Phi(V)| \le \sum_{j=1}^M(|\delta^+_j| + |\delta^-_j|) \le 2^n(\Delta/2)$ and $\|\mathcal{E}_U - \mathcal{E}_V\|_\diamond = 2\sin(\Delta/2) \ge 2\sin(|\Phi(V)|/2^n)$.

\emph{(2)} When $n \ge 3$, $k = n - 1 \ge 2$, so $\mathcal{H}_{\le n-1}^Q$ contains all $2$-local $U(1)$-conserving interactions---generating $\bigoplus_{q=0}^n \mathfrak{su}(\mathcal{H}_q)$ by Marvian's semi-universality theorem~\cite{Marvian2022,Marvian2024}---plus $(n-1)$-local diagonal operators spanning all sector-scalar $\bigoplus_q c_q I_{\mathcal{H}_q}$ with $\sum_{q=0}^n (-1)^q \binom{n}{q} c_q = 0$. Because $\chi : \prod_{q=0}^n U(\mathcal{H}_q) \to U(1)$ factors through $U(1)^{n+1}$ with exponent vector $((-1)^q)_{q=0}^n$ of greatest common divisor $1$ and connected fibers $\prod_{q=0}^n \mathrm{SU}(\mathcal{H}_q)$, $\ker\chi$ is compact and connected, so matching Lie algebras give $\mathcal{G}_{\le n-1}^{U(1)} = \ker\chi$. Setting
\begin{equation}\label{eq:ustar-def}
U_* \;:=\; \bigoplus_{q=0}^{n} e^{-i(-1)^q \Phi(V)/2^n}\, V_q \;\in\; G_Q
\end{equation}
gives $\chi(U_*) = e^{-i\Phi(V)\sum_{q=0}^n \binom{n}{q}/2^n}\chi(V) = 1$, so $U_* \in \mathcal{G}_{\le n-1}^{U(1)}$, while $U_* V^\dagger$ has spectrum $\{e^{\pm i|\Phi(V)|/2^n}\}$ of arc length $2|\Phi(V)|/2^n < \pi$, attaining $2\sin(|\Phi(V)|/2^n)$.

\emph{(3)} At $n = 2$, $i\mathrm{SWAP}|_{\mathcal{H}_1} = \begin{psmallmatrix}0 & i\\ i & 0\end{psmallmatrix}$ has determinant $+1$ ($\chi = +1$), whereas for any $U = \diag(1, e^{ia}, e^{ib}, e^{i(a+b)}) \in \mathcal{G}_{\le 1}^{U(1)}$, $(U(i\mathrm{SWAP})^\dagger)|_{\mathcal{H}_1} = \begin{psmallmatrix}0 & -i e^{ia}\\ -i e^{ib} & 0\end{psmallmatrix}$ has trace $0$ and antipodal eigenvalues $\pm i e^{i(a+b)/2}$, so $0 \in \conv(\Spec(U(i\mathrm{SWAP})^\dagger))$ and Eq.~\eqref{eq:watrous-poly} forces distance $2$.
\end{proof}

\section{Single-Pulse Codimension, Krawtchouk Hierarchy, and Perturbations}\label{sec:stationary}

\begin{figure}[t]
\centering
\resizebox{\textwidth}{!}{\begin{tikzpicture}
\begin{axis}[
    name=leftc,
    width=0.45\textwidth,
    height=4.9cm,
    ymode=log,
    xlabel={Qubit count $n$},
    ylabel={Dimension / codimension on $G_Q$},
    xmin=2.8, xmax=7.2,
    ymin=4, ymax=4000,
    xtick={3,4,5,6,7},
    grid=both,
    grid style={gray!22},
    legend style={font=\scriptsize, at={(0.03,0.97)}, anchor=north west, fill=white},
    title style={font=\small},
    title={(a) Single-pulse codimension inside $\ker\chi$}
]
\addplot[very thick, solid, mark=*, color=blue!75!black] coordinates {
    (3, 19) (4, 69) (5, 251) (6, 923) (7, 3431)
};
\addlegendentry{$\dim_{\mathbb{R}}\ker\chi = \binom{2n}{n}-1$}

\addplot[thick, dashed, mark=square*, color=red!75!black] coordinates {
    (3, 6) (4, 18) (5, 50) (6, 140) (7, 392)
};
\addlegendentry{Codimension $T_n - 1$ of $\exp(-i\mathcal{H}_{\le n-1}^Q)$}
\end{axis}

\begin{axis}[
    at={(leftc.east)},
    anchor=west,
    xshift=3.55cm,
    width=0.45\textwidth,
    height=4.9cm,
    xlabel={Energy budget $E / \pi$ ($n=3, \mathrm{CCZ}$)},
    ylabel={Min.\ diamond distance},
    xmin=0, xmax=1.0,
    ymin=0.5, ymax=2.05,
    xtick={0,0.25,0.5,0.75,1.0},
    grid=both,
    grid style={gray!22},
    legend style={font=\scriptsize, at={(0.97,0.97)}, anchor=north east, fill=white},
    title style={font=\small},
    title={(b) Energy-capped vs.\ symmetry-limited floor}
]
\addplot[very thick, solid, color=red!75!black, domain=0:0.375, samples=40]
    {2*sin(deg((3.1415926535 - 2*x*3.1415926535)/2))};
\addlegendentry{Energy cap $2\sin((\pi-2E)/2)$}

\addplot[very thick, dashed, color=blue!75!black, domain=0.375:1.0, samples=20]
    {0.76536686};
\addlegendentry{$U(1)$ locality floor $2\sin(\pi/8)$}

\addplot[only marks, mark=*, mark size=2.2pt, color=teal!80!black] coordinates {(0.375, 0.76536686)};
\addlegendentry{Bound crossover $E_* = \frac{3\pi}{8}$}
\end{axis}
\end{tikzpicture}}
\caption{(a)~Exponential growth of the real dimension $\binom{2n}{n}-1$ of $\ker\chi = \mathcal{G}_{\le n-1}^{U(1)}$ and the single-pulse stationary codimension $T_n - 1$ ($3 \le n \le 7$, Proposition~\ref{prop:extensions}(1)). (b)~Crossover on three-qubit $\mathrm{CCZ}$ ($b=\pi$) between the energy-budget floor $2\sin((\pi-2E)/2)$ for $E < E_* = 3\pi/8$ and the energy-independent $U(1)$ locality floor $2\sin(\pi/8)$ for $E \ge E_* = 3\pi/8$ (Proposition~\ref{prop:extensions}(3); joint single-pulse $(n-1)$-local attainability occurs at $E = \pi/2$ via the spectrally centered Hamiltonian $H_*$).}
\label{fig:codim}
\end{figure}
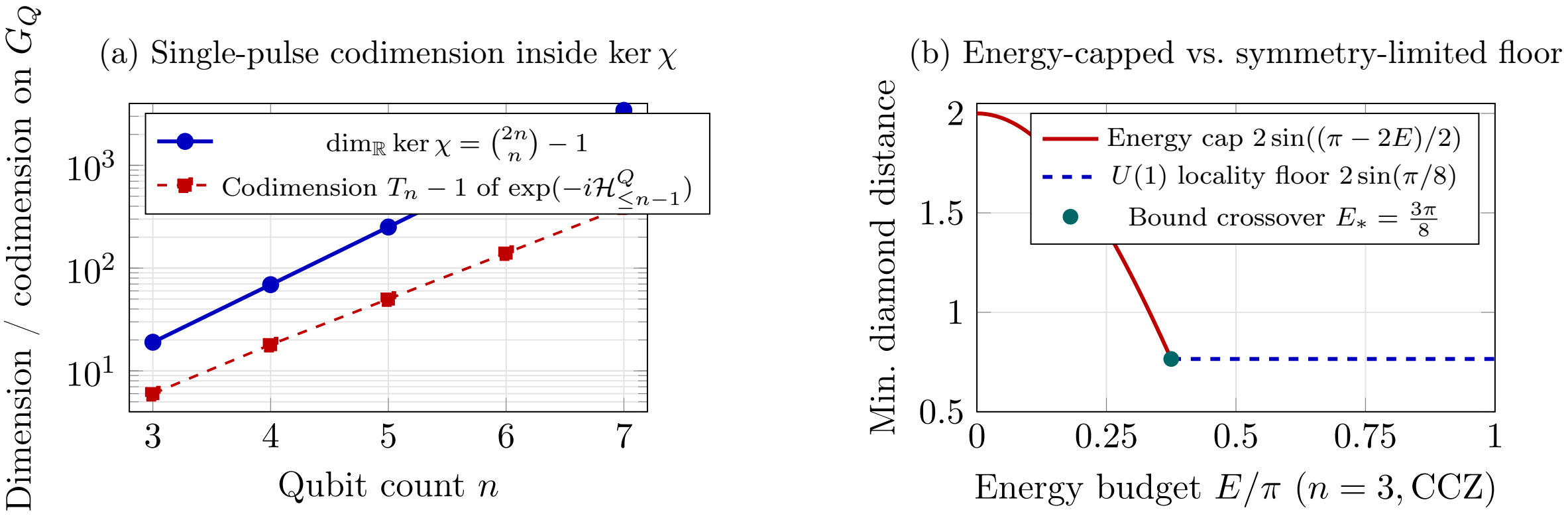

For diagonal phase gates $\mathrm{C}^{n-1}P(b) := \diag(1,\dots,1,e^{-ib})$ ($b \in (0, \pi]$, $n \ge 2$), $|\Phi| = b$, and $U_*$ in Eq.~\eqref{eq:ustar-def} (up to opposite branch sign at $b = \pi$ when $n$ is even) is generated by a single diagonal stationary pulse $e^{-i H_+}$ across all $n \ge 2$ with $(H_+)_{xx} := b\,\delta_{x,1^n} - (-1)^{n-|x|}\frac{b}{2^n} \in \mathcal{H}_{\le n-1}^Q$ ($\Tr(H_+) = b$, extreme eigenvalues $\{-2^{-n}b,\, (1 - 2^{-n})b\}$, and $\|H_+\|_{\mathrm{op}} = (1 - 2^{-n})b$; subtracting the spectral midpoint yields the \emph{spectrally centered Hamiltonian} $H_* := H_+ - \frac{b}{2}(1 - 2^{1-n})I_{2^n} \in \mathcal{H}_{\le n-1}^Q$, which has extreme eigenvalues $\pm b/2$, minimum operator norm $\|H_*\|_{\mathrm{op}} = b/2$, and $\Tr(H_*) = -(2^{n-1}-2)b$). On the full non-diagonal group $G_Q$, however, single-pulse stationary reachability has positive codimension:

\begin{proposition}[Single-Pulse Codimension, Krawtchouk Laws, and Catalytic Ancilla Dilation]\label{prop:extensions}\leavevmode
\begin{enumerate}
    \item \emph{Single-pulse codimension inside $\ker\chi$ ($n \ge 2$):} $\dim_{\mathbb{R}} \mathcal{H}_{\le n-1}^Q = \binom{2n}{n} - T_n$, where $T_n := \sum_{r=0}^{\lfloor n/2\rfloor} \frac{n!}{r!\, r!\, (n-2r)!} = [x^0](1 + x + x^{-1})^n$ ($T_2 = 3, T_3 = 7, T_4 = 19, T_5 = 51$). Hence $\{e^{-iH} : H \in \mathcal{H}_{\le n-1}^Q\}$ has Hausdorff codimension at least $T_n - 1 \ge 6$ and Haar measure zero in $\ker\chi = \mathcal{G}_{\le n-1}^{U(1)}$ ($\dim_{\mathbb{R}}\ker\chi = \binom{2n}{n} - 1$) for all $n \ge 3$ (Fig.~\ref{fig:codim}(a)).
    \item \emph{Krawtchouk determinant hierarchy for $k$-local $U(1)$ circuits ($1 \le k \le n - 1$):} Every $U = \bigoplus_{q=0}^n U_q \in \mathcal{G}_{\le k}^{U(1)}$ satisfies the $n - k$ Krawtchouk identities $\prod_{q=0}^n (\det U_q)^{K_m(q; n)} = 1$ ($k + 1 \le m \le n$), where $K_m(q; n) := \sum_{r=0}^m (-1)^r \binom{q}{r}\binom{n-q}{m-r}$.
    \item \emph{Energy budgets and approximate symmetry stability:} Under a single-pulse energy cap $\|H\|_{\mathrm{op}} \le E$ ($b \in (0, \pi]$, $2E < b$)~\cite{Yang2022JPhysA}, every (diagonal or non-diagonal) Hermitian $H$ obeys $\|\mathcal{E}_{e^{-iH}} - \mathcal{E}_{\mathrm{C}^{n-1}P(b)}\|_\diamond \ge 2\sin((b - 2E)/2)$, crossing the $(n-1)$-local $U(1)$ lower bound $2\sin(b/2^n)$ at $E_* = \frac{1}{2}(1 - 2^{1-n})b$ (while joint $(n-1)$-local norm-capped attainability of $2\sin(b/2^n)$ occurs at $E = b/2$ via the spectrally centered Hamiltonian $H_*$; Fig.~\ref{fig:codim}(b)). If $U_{\mathrm{actual}}$ lies within diamond distance $\delta$ of $\mathcal{G}_{\le n-1}^{\mathrm{par}}$~\cite{VanLuijk2024JPhysA}, $\|\mathcal{E}_{U_{\mathrm{actual}}} - \mathcal{E}_V\|_\diamond \ge \max(0,\, 2\sin(|\Phi(V)|/2^n) - \delta)$.
    \item \emph{Zero-error $2$-local $U(1)$ bypass with one clean ancilla~\cite{Marvian2022}:} On $\mathcal{H} \otimes \mathbb{C}^2_{\mathrm{anc}}$ ($n \ge 2$, $Q_{\mathrm{tot}} = Q + N_{\mathrm{anc}}$), fixing global phase so $V_0 = [1]$ (leaving $\mathcal{E}_V$ unchanged), placing $V_q$ on $\mathcal{H}_q \otimes |0\rangle_{\mathrm{anc}}$ ($0 \le q \le n$), $\diag((\det V_q)^{-1}, 1, \dots, 1)$ on $\mathcal{H}_{q-1} \otimes |1\rangle_{\mathrm{anc}}$ ($1 \le q \le n$), and $[1]$ on $\mathcal{H}_n \otimes |1\rangle_{\mathrm{anc}}$ defines $\widetilde{V} \in \bigoplus_{q=0}^{n+1} \mathrm{SU}(\widetilde{\mathcal{H}}_q)$, synthesized with zero error on clean $|0\rangle_{\mathrm{anc}}$ by $2$-local $U(1)$ gates on $n + 1 \ge 3$ qubits (whereas initializing this specific catalytic dilation $\widetilde{V}$ with a maximally mixed ancilla $\frac{1}{2}I_2$ yields $\frac{1}{2}\mathcal{E}_V + \frac{1}{2}\mathcal{E}_{V_{\mathrm{corr}}}$, which fails to cancel the defect---e.g., remaining at diamond distance $\ge 1$ from $\mathcal{E}_{\mathrm{CCZ}}$ at $n = 3$; determining minimum errors over arbitrary mixed-ancilla protocols beyond this dilation remains open).
\end{enumerate}
\end{proposition}

\begin{proof}
In~(1), expanding in $\{I_2, Z, \sigma_+, \sigma_-\}^{\otimes n}$ shows that weight-$n$ strings commuting with $Q$ contain $r$ factors $\sigma_+$, $r$ factors $\sigma_-$, and $n - 2r$ factors $Z$ ($0 \le r \le \lfloor n/2\rfloor$), spanning $T_n$ independent Hermitian directions inside $\Herm^Q(\mathcal{H})$ ($\dim_{\mathbb{R}} = \sum_q \binom{n}{q}^2 = \binom{2n}{n}$). In~(2), $S_m := \sum_{|S|=m}\prod_{j\in S} Z_j$ has weight $m > k$, vanishes against $\mathcal{H}_{\le k}^Q$, and acts on $\mathcal{H}_q$ as $K_m(q;n)I_{\mathcal{H}_q}$; Liouville integration gives the $n-k$ identities. In~(3), for any $H \in \Herm(\mathcal{H})$ with $\|H\|_{\mathrm{op}} \le E$ and $V = \mathrm{C}^{n-1}P(b)$, normal-operator residual bounds $\|(e^{-iH}V^\dagger - e^{ib}I)|1^n\rangle\| = \|(e^{-iH}-I)|1^n\rangle\| \le 2\sin(E/2)$ and $\|(e^{-iH}V^\dagger - I)|0^n\rangle\| \le 2\sin(E/2)$ force $\Spec(e^{-iH}V^\dagger)$ to contain eigenphases in $[b - E, b + E]$ and $[-E, E]$, whose minimal covering arc has length at least $b - 2E$ whenever $2E < b \le \pi$; approximate-symmetry stability follows from the triangle inequality. In~(4), $\det(\widetilde{V}|_{\widetilde{\mathcal{H}}_q}) = (\det V_q)(\det V_q)^{-1} = 1$ ($1 \le q \le n$) places $\widetilde{V}$ in the $2$-local $U(1)$ semi-universal subgroup~\cite{Marvian2022}; when $V = \mathrm{CCZ}$ ($n = 3$, $\det V_1 = \det V_2 = +1$, $\det V_3 = -1$), the $|1\rangle_{\mathrm{anc}}$ branch $V_{\mathrm{corr}}$ flips the phase of the first weight-$2$ basis state in $\mathcal{H}_2$ (say $|011\rangle$) while fixing $|000\rangle$, so initializing the ancilla in $\frac{1}{2}I_2$ maps $|\psi_0\rangle := \frac{1}{\sqrt{2}}(|000\rangle + |011\rangle)$ to $\frac{1}{2}(|\psi_0\rangle\langle\psi_0| + |\psi_0^\perp\rangle\langle\psi_0^\perp|)$ versus $\mathcal{E}_{\mathrm{CCZ}}(|\psi_0\rangle\langle\psi_0|) = |\psi_0\rangle\langle\psi_0|$ of trace-norm difference $1$, proving $\|\frac{1}{2}\mathcal{E}_V + \frac{1}{2}\mathcal{E}_{V_{\mathrm{corr}}} - \mathcal{E}_V\|_\diamond \ge 1$.
\end{proof}

\section{Exact All-Phase Global Mixed-Unitary Optimality}\label{sec:cptp}

We now derive the central mixed-unitary optimality formula~\eqref{eq:central-optimal-formula} across $\overline{\conv}\{\mathcal{E}_U : U \in \mathcal{G}_{\le n-1}^{U(1)}\}$ for \emph{every} phase $\Phi(V) \in (-\pi, \pi]$, extending randomized unitary mixing~\cite{Wallman2016,Hastings2017,Campbell2017,Akibue2024} to continuous symmetry-restricted Lie subgroups.

\begin{theorem}[Two-Unitary Asymmetric Chord Mixture Across $G_Q$]\label{thm:chord}
Let $V = \bigoplus_{q=0}^n V_q \in G_Q$ have $\Phi(V) = \operatorname{Arg}\chi(V) \neq 0$, assuming either $n \ge 3$ (arbitrary $V \in G_Q$) or $n = 2$ with diagonal $V \in G_Q$ (such as $V = \mathrm{C}P(b)$, $|\Phi(V)| = |b| \in (0, \pi]$). Set $\alpha := \frac{|\Phi(V)|}{2^n}$ and $\beta := \frac{2\pi - |\Phi(V)|}{2^n}$ ($\alpha + \beta = \frac{\pi}{2^{n-1}} \le \frac{\pi}{2}$), and $p_{\mathrm{opt}} := \frac{\sin\alpha\cos\beta}{\sin(\alpha + \beta)} \in (0, \frac{1}{2}]$. Defining $\sigma := \operatorname{sgn}(\Phi(V))$, $U_+ := \bigoplus_{q=0}^n e^{-i(-1)^q\sigma\alpha} V_q$, and $U_- := \bigoplus_{q=0}^n e^{+i(-1)^q\sigma\beta} V_q \in \mathcal{G}_{\le n-1}^{U(1)}$, the two-unitary mixture $\Lambda_{\mathrm{opt}} := (1 - p_{\mathrm{opt}})\mathcal{E}_{U_+} + p_{\mathrm{opt}}\mathcal{E}_{U_-}$ achieves
\begin{equation}\label{eq:chord-bound}
\bigl\|\Lambda_{\mathrm{opt}} - \mathcal{E}_V\bigr\|_\diamond \;=\; 2\sin\!\left(\frac{|\operatorname{Arg}\chi(V)|}{2^n}\right)\sin\!\left(\frac{2\pi - |\operatorname{Arg}\chi(V)|}{2^n}\right).
\end{equation}
\end{theorem}

\begin{proof}
Direct evaluation gives $\chi(U_+) = \chi(U_-) = 1$, so $U_\pm \in \mathcal{G}_{\le n-1}^{U(1)}$ (at $n = 2$, any diagonal $D \in G_Q$ with $\chi(D) = 1$ satisfies $\phi_{00} - \phi_{01} - \phi_{10} + \phi_{11} \in 2\pi\mathbb{Z}$ and hence lies in $\mathcal{G}_{\le 1}^{U(1)}$). Set $\widetilde{\Lambda}(p) := ((1 - p)\mathcal{E}_{U_+} + p\,\mathcal{E}_{U_-})\circ\mathcal{E}_V^{-1}$. Since $W_+ := U_+ V^\dagger = \exp(-i\sigma\alpha Z^{\otimes n})$ and $W_- := U_- V^\dagger = \exp(+i\sigma\beta Z^{\otimes n})$, decomposing $\mathcal{H} = \mathcal{H}_{-\sigma} \oplus \mathcal{H}_{+\sigma}$ ($M = 2^{n-1}$) gives $((\widetilde{\Lambda}(p) - \id_D)(X))_{12} = (z(p) - 1)X_{12}$ and $(21)$-block $(\overline{z(p)} - 1)X_{21}$ with diagonal blocks $0$, where $z(p) := (1-p)e^{2i\alpha} + p e^{-2i\beta}$. Testing on $\frac{1}{\sqrt{2}}(|u_1,0\rangle + |u_2,1\rangle)$ gives lower bound $|z(p)-1|$, while defining $U_\psi := e^{i\psi/2}I_{\mathcal{H}_{-\sigma}} \oplus e^{-i\psi/2}I_{\mathcal{H}_{+\sigma}}$ (for which $\mathcal{E}_{U_\psi}(X)_{12} = e^{i\psi}X_{12}$) and writing $\widetilde{\Lambda}(p) - \id_D = \frac{|z(p)-1|}{2}(\mathcal{E}_{U_\theta} - \mathcal{E}_{U_{\theta+\pi}})$ ($\theta := \arg(z(p)-1)$) gives upper bound $|z(p)-1|$. Orthogonal projection of $1 \in \mathbb{C}$ onto the chord $[e^{2i\alpha}, e^{-2i\beta}]$ occurs at $p = p_{\mathrm{opt}}$, where $|z(p_{\mathrm{opt}}) - 1| = 2\sin\alpha\sin\beta$ (whereas choosing $p_{\mathrm{real}} := \frac{\sin(2\alpha)}{\sin(2\alpha)+\sin(2\beta)}$ so $z(p_{\mathrm{real}}) \in \mathbb{R}$ realizes real-axis Pauli-$Z^{\otimes n}$ dephasing of strictly larger distance $\frac{2\sin\alpha\sin\beta}{\cos(\alpha - \beta)}$ whenever $|\Phi(V)| \in (0, \pi)$).
\end{proof}

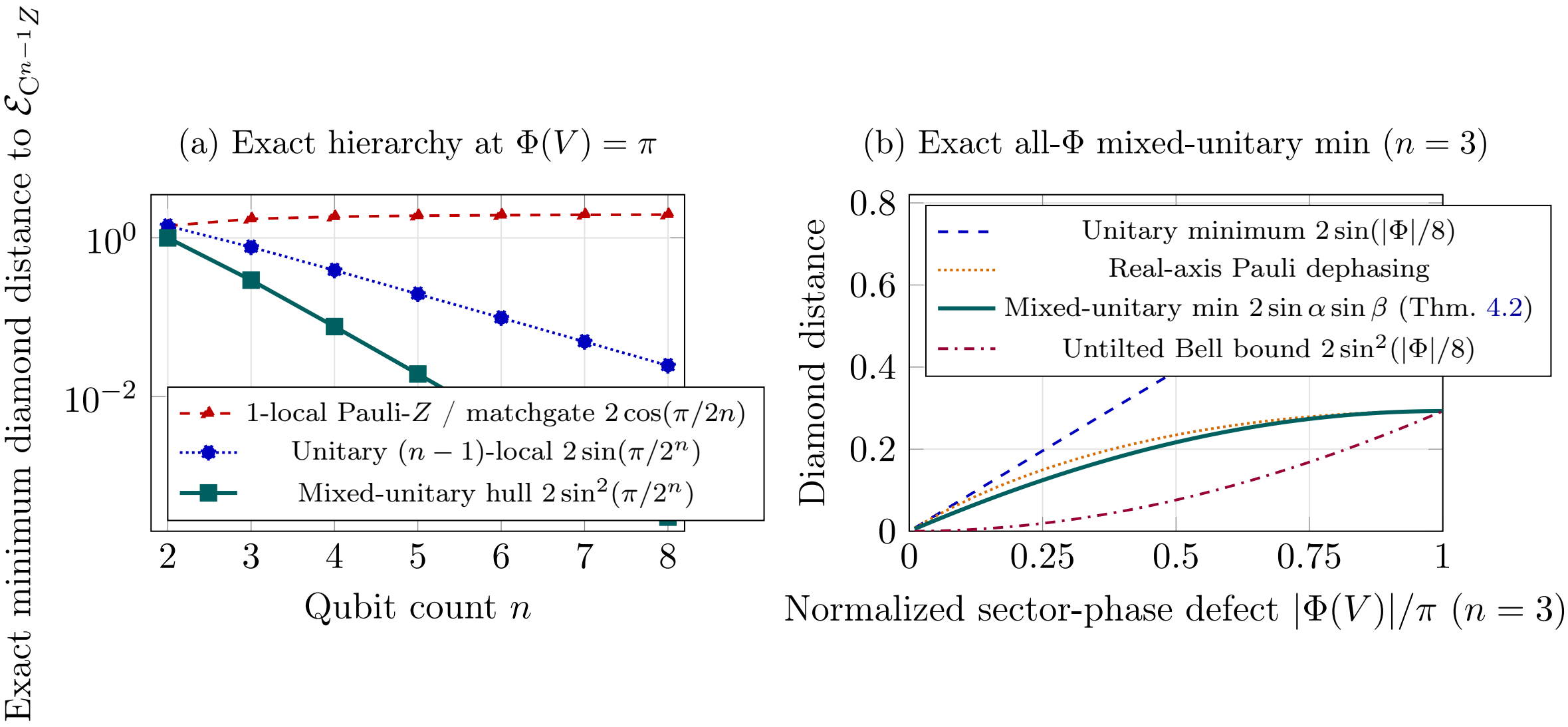
\begin{figure}[t]
\centering
\resizebox{\textwidth}{!}{\begin{tikzpicture}
\begin{axis}[
    name=leftplot,
    width=0.45\textwidth,
    height=5.1cm,
    ymode=log,
    xlabel={Qubit count $n$},
    ylabel={Exact minimum diamond distance to $\mathcal{E}_{\mathrm{C}^{n-1}Z}$},
    xmin=1.8, xmax=8.2,
    ymin=2e-4, ymax=3.5,
    xtick={2,3,4,5,6,7,8},
    grid=both,
    grid style={gray!22},
    legend style={font=\scriptsize, at={(0.03,0.03)}, anchor=south west, fill=white},
    title style={font=\small},
    title={(a) Exact hierarchy at $\Phi(V)=\pi$}
]
\addplot[thick, dashed, mark=triangle*, color=red!75!black] coordinates {
    (2, 1.41421356) (3, 1.73205081) (4, 1.84775907) (5, 1.90211303)
    (6, 1.93185165) (7, 1.94985582) (8, 1.96157056)
};
\addlegendentry{1-local Pauli-$Z$ / matchgate $2\cos(\pi/2n)$}

\addplot[thick, densely dotted, mark=*, color=blue!75!black] coordinates {
    (2, 1.41421356) (3, 0.76536686) (4, 0.39018064) (5, 0.19603428)
    (6, 0.09813535) (7, 0.04908246) (8, 0.02454308)
};
\addlegendentry{Unitary $(n-1)$-local $2\sin(\pi/2^n)$}

\addplot[very thick, solid, mark=square*, color=teal!75!black] coordinates {
    (2, 1.00000000) (3, 0.29289322) (4, 0.07612047) (5, 0.01921472)
    (6, 0.00481527) (7, 0.00120454) (8, 0.00030118)
};
\addlegendentry{Mixed-unitary hull $2\sin^2(\pi/2^n)$}
\end{axis}

\begin{axis}[
    at={(leftplot.east)},
    anchor=west,
    xshift=2.35cm,
    width=0.45\textwidth,
    height=5.1cm,
    xlabel={Normalized sector-phase defect $|\Phi(V)|/\pi$ ($n=3$)},
    ylabel={Diamond distance},
    xmin=0, xmax=1.0,
    ymin=0, ymax=0.82,
    xtick={0,0.25,0.5,0.75,1.0},
    grid=both,
    grid style={gray!22},
    legend style={font=\scriptsize, at={(0.03,0.97)}, anchor=north west, fill=white},
    title style={font=\small},
    title={(b) Exact all-$\Phi$ mixed-unitary min ($n=3$)}
]
\addplot[thick, dashed, color=blue!75!black, domain=0.01:1.0, samples=60]
    {2*sin(deg(x*3.1415926535/8))};
\addlegendentry{Unitary minimum $2\sin(|\Phi|/8)$}

\addplot[thick, densely dotted, color=orange!85!black, domain=0.01:0.99, samples=60]
    {2*sin(deg(x*3.1415926535/8))*sin(deg((2-x)*3.1415926535/8))/cos(deg((2-2*x)*3.1415926535/8))};
\addlegendentry{Real-axis Pauli dephasing}

\addplot[very thick, solid, color=teal!75!black, domain=0.01:1.0, samples=60]
    {2*sin(deg(x*3.1415926535/8))*sin(deg((2-x)*3.1415926535/8))};
\addlegendentry{Mixed-unitary min $2\sin\alpha\sin\beta$ (Thm.~\ref{thm:tilted-bell})}

\addplot[thick, dashdotted, color=purple!80!black, domain=0.01:1.0, samples=60]
    {2*(sin(deg(x*3.1415926535/8)))^2};
\addlegendentry{Untilted Bell bound $2\sin^2(|\Phi|/8)$}
\end{axis}
\end{tikzpicture}}
\caption{(a)~Exact ancilla-free diamond-norm distance hierarchy to $\mathrm{C}^{n-1}Z$ ($\Phi(V)=\pi$, $2 \le n \le 8$) across $1$-local diagonal Pauli-$Z$ rotations (diagonal $1$-local matchgates) $2\cos(\pi/2n)$, multi-pulse $(n-1)$-local $U(1)$ unitaries $2\sin(\pi/2^n)$, and optimal mixed-unitary channels $2\sin^2(\pi/2^n)$. (b)~Across all normalized phase defects $|\Phi(V)|/\pi \in (0, 1]$ ($n = 3$), Theorem~\ref{thm:tilted-bell} proves that the two-unitary chord mixture $2\sin(|\Phi|/8)\sin((2\pi-|\Phi|)/8)$ (solid) is the \emph{exact global mixed-unitary minimum}, strictly below real-axis Pauli dephasing (dotted) and closing the gap to the untilted Bell bound $2\sin^2(|\Phi|/8)$ (dash-dotted).}
\label{fig:hierarchy}
\end{figure}

Testing against an untilted global Bell projector $2|\Phi^+\rangle\langle\Phi^+| - I_{D^2}$ yields only the weaker lower bound $2\sin^2(|\Phi(V)|/2^n)$ (for instance, on $\mathrm{C}^2 T$ at $n = 3, |\Phi| = \pi/4$, $2\sin^2(\pi/32) \approx 0.0192$ versus Eq.~\eqref{eq:chord-bound} $= 2\sin(\pi/32)\sin(7\pi/32) \approx 0.1244$, a $6.47$-fold gap; Fig.~\ref{fig:hierarchy}(b)). By tilting the relative phase between the even- and odd-parity Bell sectors to match the chord normal $\eta = \alpha - \beta$, we prove that Eq.~\eqref{eq:chord-bound} is \emph{globally optimal across the closed mixed-unitary convex hull for every phase $\Phi(V) \in (-\pi, \pi]$}:

\begin{theorem}[Exact All-Phase Global Mixed-Unitary Optimality via Tilted Sector-Bell Duality]\label{thm:tilted-bell}
Let $n \ge 2$, let $V \in G_Q$ be any $U(1)$-conserving unitary with $\Phi(V) = \operatorname{Arg}\chi(V) \in (-\pi, \pi]$, and let $\Lambda \in \overline{\conv}\{\mathcal{E}_U : U \in \mathcal{G}_{\le n-1}^{\mathrm{par}}\}$ be \emph{any} mixed-unitary channel in the closed convex hull of $(n-1)$-local parity-conserving unitary channels. Then
\begin{equation}\label{eq:all-phi-lb}
\bigl\|\Lambda - \mathcal{E}_V\bigr\|_\diamond \;\ge\; 2\sin\!\left(\frac{|\operatorname{Arg}\chi(V)|}{2^n}\right)\sin\!\left(\frac{2\pi - |\operatorname{Arg}\chi(V)|}{2^n}\right).
\end{equation}
Consequently, for \emph{every} $n \ge 3$ and \emph{every} $V \in G_Q$ (and for every diagonal $V \in G_Q$, including $\mathrm{C}P(b)$, at $n = 2$),
\begin{equation}\label{eq:all-phi-exact}
\min_{\Lambda \in \overline{\conv}\{\mathcal{E}_U : U \in \mathcal{G}_{\le n-1}^{U(1)}\}} \bigl\|\Lambda - \mathcal{E}_V\bigr\|_\diamond
\;=\; \min_{\Lambda \in \overline{\conv}\{\mathcal{E}_U : U \in \mathcal{G}_{\le n-1}^{\mathrm{par}}\}} \bigl\|\Lambda - \mathcal{E}_V\bigr\|_\diamond
\;=\; 2\sin\!\left(\frac{|\operatorname{Arg}\chi(V)|}{2^n}\right)\sin\!\left(\frac{2\pi - |\operatorname{Arg}\chi(V)|}{2^n}\right),
\end{equation}
which specializes at $\chi(V) = -1$ ($|\Phi(V)| = \pi$, including $\mathrm{C}^{n-1}Z$) to $2\sin^2(\pi/2^n)$.
\end{theorem}

\begin{proof}
If $\Phi(V) = 0$ the right-hand side is $0$. Assume $\Phi(V) \neq 0$, set $\sigma := \operatorname{sgn}(\Phi(V)) \in \{\pm 1\}$, $\alpha := \frac{|\Phi(V)|}{2^n}$, $\beta := \frac{2\pi - |\Phi(V)|}{2^n}$, and $\eta := \alpha - \beta = \frac{|\Phi(V)| - \pi}{2^{n-1}}$. Order the parity sectors as $\mathcal{H}_{-\sigma} \oplus \mathcal{H}_{+\sigma}$ ($\dim = M = 2^{n-1}$); then every $U \in \mathcal{G}_{\le n-1}^{\mathrm{par}}$ defines $W := U V^\dagger = W_1 \oplus W_2$ ($W_1 = W_{-\sigma}, W_2 = W_{+\sigma} \in U(M)$) satisfying $\det W_1 / \det W_2 = (\overline{\chi(V)})^{-\sigma} = e^{+i|\Phi(V)|}$. Let $|\Phi_s\rangle := M^{-1/2}\sum_{j=1}^M |e^{(s)}_j, e^{(s)}_j\rangle$ ($s \in \{1, 2\}$) be the canonical maximally entangled states on $\mathcal{H}_{-\sigma}\otimes\mathcal{H}_{-\sigma}$ and $\mathcal{H}_{+\sigma}\otimes\mathcal{H}_{+\sigma}$, so $|\Phi^+\rangle = \frac{1}{\sqrt{2}}(|\Phi_1\rangle + |\Phi_2\rangle)$ is the global Bell state on $\mathcal{H}\otimes\mathcal{H}$ and $\mathcal{S}_2 := \Span\{|\Phi_1\rangle, |\Phi_2\rangle\}$ is an orthonormal two-dimensional subspace. Define the tilted Hermitian witness operator
\begin{equation}\label{eq:tilted-witness}
R_\eta \;:=\; e^{i\eta}|\Phi_1\rangle\langle\Phi_2| + e^{-i\eta}|\Phi_2\rangle\langle\Phi_1| + \bigl(|\Phi_1\rangle\langle\Phi_1| + |\Phi_2\rangle\langle\Phi_2| - I_{D^2}\bigr).
\end{equation}
On $\mathcal{S}_2$, $R_\eta|_{\mathcal{S}_2} = \begin{psmallmatrix}0 & e^{i\eta}\\ e^{-i\eta} & 0\end{psmallmatrix}$ has eigenvalues $\pm 1$, while $R_\eta|_{\mathcal{S}_2^\perp} = -I_{\mathcal{S}_2^\perp}$ has eigenvalue $-1$, so $\|R_\eta\|_{\mathrm{op}} = 1$. On the target state $\rho_{\mathrm{id}} := |\Phi^+\rangle\langle\Phi^+|$, $\Tr(R_\eta \rho_{\mathrm{id}}) = \cos\eta = \cos(\alpha - \beta)$.

For any $W = W_1 \oplus W_2$, set $u_s := \langle\Phi_s|(W_s \otimes I_M)|\Phi_s\rangle = \frac{1}{M}\Tr(W_s)$ ($s \in \{1, 2\}$). Decomposing $(W \otimes I_D)|\Phi^+\rangle = \frac{u_1}{\sqrt{2}}|\Phi_1\rangle + \frac{u_2}{\sqrt{2}}|\Phi_2\rangle + |\xi_\perp\rangle$ with $|\xi_\perp\rangle \in \mathcal{S}_2^\perp$ and $\|\xi_\perp\|^2 = 1 - \frac{|u_1|^2 + |u_2|^2}{2}$ gives, for $\rho_W := (\mathcal{E}_W \otimes \id_D)(|\Phi^+\rangle\langle\Phi^+|)$,
\begin{equation}\label{eq:phase-shift-id}
\Tr(R_\eta \rho_W) \;=\; \operatorname{Re}\bigl(e^{-i\eta} u_1 \overline{u_2}\bigr) + \frac{|u_1|^2 + |u_2|^2}{2} - 1 \;=\; 2\,\Bigl|\frac{e^{-i\eta/2} u_1 + e^{+i\eta/2} u_2}{2}\Bigr|^2 - 1.
\end{equation}
Now define the phase-shifted unitaries $\widetilde{W}_1 := e^{-i\eta/2} W_1$ and $\widetilde{W}_2 := e^{+i\eta/2} W_2 \in U(M)$. Because $M\eta = 2^{n-1}(\alpha - \beta) = |\Phi(V)| - \pi$, their determinant ratio is \emph{independent of $|\Phi(V)|$}:
\begin{equation}
\frac{\det\widetilde{W}_1}{\det\widetilde{W}_2} \;=\; e^{-i M\eta}\,\frac{\det W_1}{\det W_2} \;=\; e^{-i(|\Phi(V)| - \pi)} e^{i|\Phi(V)|} \;=\; e^{i\pi} \;=\; -1.
\end{equation}
Write the eigenvalues of $\widetilde{W}_1, \widetilde{W}_2$ as $\{e^{i\tilde{\theta}_j}\}_{j=1}^M, \{e^{i\tilde{\phi}_j}\}_{j=1}^M$ with $\sum_{j=1}^M(\tilde{\theta}_j - \tilde{\phi}_j) = \pi + 2\pi m$ ($m \in \mathbb{Z}$). Rotating all $\tilde{\theta}_j, \tilde{\phi}_j$ by a common global phase reduces maximizing $|\frac{1}{2M}\sum_{j=1}^M(e^{i\tilde{\theta}_j} + e^{i\tilde{\phi}_j})|$ to maximizing $F := \frac{1}{2M}\sum_{j=1}^M(\cos\tilde{\theta}_j + \cos\tilde{\phi}_j)$. At any critical point, Lagrange multipliers force $\sin\tilde{\theta}_j = \sin\varphi = -\sin\tilde{\phi}_j$ ($\varphi \in [-\frac{\pi}{2}, \frac{\pi}{2}]$), so $\tilde{\theta}_j \in \{\varphi, \pi-\varphi\}$ and $\tilde{\phi}_j \in \{-\varphi, \pi+\varphi\}$. If fewer than $2M$ angles choose the $+\cos\varphi$ branch, $F \le \frac{M-1}{M} < \cos(\frac{\pi}{2M}) = \cos(\frac{\pi}{2^n})$ for all $M = 2^{n-1} \ge 2$; if all $2M$ angles choose $+\cos\varphi$, then $2M\varphi = \pi + 2\pi m'$ ($m' \in \mathbb{Z}$), whose maximum $\cos\varphi$ is $\cos(\frac{\pi}{2M}) = \cos(\frac{\alpha+\beta}{2})$ at $m' \in \{0, -1\}$. Substituting $|\frac{1}{2}(e^{-i\eta/2}u_1 + e^{i\eta/2}u_2)| \le \cos(\frac{\alpha+\beta}{2})$ into Eq.~\eqref{eq:phase-shift-id} yields
\begin{equation}
\Tr(R_\eta \rho_W) \;\le\; 2\cos^2\!\left(\frac{\alpha + \beta}{2}\right) - 1 \;=\; \cos(\alpha + \beta).
\end{equation}
By convexity and continuity of $\Lambda \in \overline{\conv}\{\mathcal{E}_U : U \in \mathcal{G}_{\le n-1}^{\mathrm{par}}\}$, unitary invariance gives
\begin{equation}
\bigl\|\Lambda - \mathcal{E}_V\bigr\|_\diamond \;\ge\; \Tr\Bigl(R_\eta\bigl(\rho_{\mathrm{id}} - (\Lambda\circ\mathcal{E}_V^{-1}\otimes\id_D)(|\Phi^+\rangle\langle\Phi^+|)\bigr)\Bigr) \;\ge\; \cos(\alpha - \beta) - \cos(\alpha + \beta) \;=\; 2\sin\alpha\sin\beta,
\end{equation}
proving Eq.~\eqref{eq:all-phi-lb} and, together with Theorem~\ref{thm:chord}, Eq.~\eqref{eq:all-phi-exact}.
\end{proof}

\begin{table}[t]
\centering
\footnotesize
\caption{Exact ancilla-free diamond-norm approximation limits on $n$ qubits established in this work.}
\label{tab:comparison}
\begin{tabular}{@{}p{4.6cm}p{4.6cm}p{2.6cm}p{2.3cm}@{}}
\toprule
Admissible physical operation class & Exact minimum diamond distance & Target scope & Scaling ($\Phi=\pi$) \\
\midrule
$1$-local diagonal Pauli-$Z$ / matchgates $e^{i\sum_j \theta_j Z_j}$ & $2\cos(\pi/2n)$ & $\mathrm{C}^{n-1}Z$ ($n \ge 2$) & $2 - \frac{\pi^2}{4n^2} \to 2$ \\
\addlinespace[3pt]
Multi-pulse $(n-1)$-local $U(1)$ unitaries $\mathcal{G}_{\le n-1}^{U(1)}$ & $2\sin\bigl(|\operatorname{Arg}\chi(V)|/2^n\bigr)$ & All $V \in G_Q$ ($n \ge 3$); diag.\ $V$ ($n = 2$) & $2\pi / 2^n$ \\
\addlinespace[3pt]
Mixed-unitary hull $\overline{\conv}\{\mathcal{E}_U : U \in \mathcal{G}_{\le n-1}^{U(1)}\}$ & $2\sin\frac{|\operatorname{Arg}\chi(V)|}{2^n}\sin\frac{2\pi-|\operatorname{Arg}\chi(V)|}{2^n}$ & All $V \in G_Q$ ($n \ge 3$); diag.\ $V$ ($n = 2$) & $2\pi^2 / 4^n$ \\
\bottomrule
\end{tabular}
\end{table}

\section{Open-System GKSL Semigroups and Diagonal Matchgate Contrast}\label{sec:gksl}

One might ask whether continuous-time open-system dissipation strongly commuting with parity~\cite{Lindblad1976,BucaProsen2012,Hahn2025JPhysA} ($[L_a(t), Z^{\otimes n}] = 0$) can induce a coherent cross-parity determinant rotation without ancillas, or how $(n-1)$-local $U(1)$ circuits compare with $1$-local diagonal Pauli-$Z$ rotations (the diagonal $1$-local subgroup of free-fermion matchgate evolutions~\cite{TerhalDiVincenzo2002,Fukai2025JPhysA}). As proved in Appendix~\ref{app:gksl}, strongly parity-symmetric $(n-1)$-local Lindblad semigroups purely contract the cross-parity superoperator determinant along the positive real interval $(0, 1]$:

\begin{proposition}[GKSL Cross-Parity Determinant Contraction and Diagonal Matchgate Limit]\label{prop:gksl}\leavevmode
\begin{enumerate}
    \item \emph{Zero dissipative cross-parity determinant phase drift:} For any $T > 0$ and any piecewise-continuous GKSL generator $\mathcal{L}(t)(\rho) = -i[H(t), \rho] + \sum_{a=1}^m (L_a(t)\rho L_a(t)^\dagger - \frac{1}{2}\{L_a(t)^\dagger L_a(t), \rho\})$ whose $H(t) \in \mathcal{H}_{\le n-1}$ and jump operators $L_a(t) \in \Span_{\mathbb{C}}(\mathcal{H}_{\le n-1})$ commute with $Z^{\otimes n}$, the cross-parity coherence block $\rho_{+-} : \mathcal{H}_- \to \mathcal{H}_+$ evolves with real positive superoperator determinant $\det\Phi_{+-}(T) \in (0, 1]$ (Eq.~\eqref{eq:gksl-det}), attaining $\det\Phi_{+-}(T) = 1$ if and only if every $L_a(t)$ is proportional to $I_{2^n}$ almost everywhere on $[0, T]$ (equivalently, at every continuity point $t \in [0, T]$). (Note that for unitary $V \in G_Q$, $\det(\mathcal{E}_{V,+-}) = \chi(V)^M$, which equals $+1$ on $\mathrm{C}^{n-1}Z$ since $M = 2^{n-1}$ is even; determining the minimum diamond distance over general non-mixed-unitary parity-covariant CPTP channels outside the mixed-unitary hull remains open.)
    \item \emph{$1$-local diagonal Pauli-$Z$ rotations (diagonal $1$-local matchgates):} Across $\mathcal{U}_1^{\mathrm{diag}} := \{\exp(i\sum_{j=1}^n \theta_j Z_j)\} \subset \mathrm{Spin}(2n)$, $\min_{U \in \mathcal{U}_1^{\mathrm{diag}}}\|\mathcal{E}_U - \mathcal{E}_{\mathrm{C}^{n-1}Z}\|_\diamond = 2\cos(\pi/2n)$ for all $n \ge 2$.
\end{enumerate}
\end{proposition}

\section{Discussion and Outlook}\label{sec:discussion}

The exact optimal error formula~\eqref{eq:central-optimal-formula} established in Theorems~\ref{thm:chord} and~\ref{thm:tilted-bell}, paired with the coherent distance law of Theorem~\ref{thm:chi-unitary}, bridges symmetry-restricted quantum circuit theory~\cite{Marvian2022,Marvian2024,Marvian2024PRL} and probabilistic unitary synthesis~\cite{Wallman2016,Hastings2017,Campbell2017,Campbell2019,Akibue2024}. Whereas Marvian's sector-determinant theorem~\cite{Marvian2022} proves qualitative non-reachability whenever $\chi(V) \neq 1$, and whereas Hastings~\cite{Hastings2017}, Campbell~\cite{Campbell2017}, and Akibue, Kato, and Tani~\cite{Akibue2024} analyze discrete or asymptotic symmetry-free gate-set synthesis, Theorem~\ref{thm:tilted-bell} yields an analytical closed-form minimax solution over the continuous Lie group $\mathcal{G}_{\le n-1}^{U(1)} = \ker\chi$ ($n \ge 3$). Notably, for intermediate non-Clifford targets such as $\mathrm{C}^{n-1}T$ ($|\Phi| = \pi/4$), asymmetric chord projection strictly outperforms real-axis Pauli-$Z^{\otimes n}$ dephasing by the factor $\cos(3\pi/2^{n+1}) < 1$. Three open problems remain: (i)~deriving closed-form multi-pulse unitary and mixed-unitary diamond-norm distances for fixed few-body locality $2 \le k \le n - 2$ ($n \ge 4$) from the $n - k$ Krawtchouk invariants of Proposition~\ref{prop:extensions}(2); (ii)~determining whether general non-mixed-unitary parity-covariant CPTP channels or mixed-ancilla protocols can beat Eq.~\eqref{eq:all-phi-lb}; and (iii)~extending the tilted sector-Bell witness~\eqref{eq:tilted-witness} to non-Abelian $\mathrm{SU}(d)$-equivariant qudit circuits~\cite{Marvian2024PRL,Hulse2024}.

\appendix
\section{Technical Proof of Proposition~\ref{prop:gksl}}\label{app:gksl}

\emph{Part~(1).} Writing $H(t) = H_+ \oplus H_-$ and $L_a(t) = L_{a,+} \oplus L_{a,-}$, $(n-1)$-locality gives $\Tr(Z^{\otimes n} H) = \Tr(Z^{\otimes n} L_a) = 0$, so $\Tr H_+ = \Tr H_- \in \mathbb{R}$ and $\Tr L_{a,+} = \Tr L_{a,-} \in \mathbb{C}$. On $\rho_{+-} \in \mathbb{C}^{M\times M}$ ($M = 2^{n-1}$), $\dot{\rho}_{+-} = \mathcal{L}_{+-}(t)(\rho_{+-}) = K_+\rho_{+-} + \rho_{+-} K_-^\dagger + \sum_a L_{a,+}\rho_{+-} L_{a,-}^\dagger$ with $K_\pm = -i H_\pm - \frac{1}{2}\sum_a L_{a,\pm}^\dagger L_{a,\pm}$. Taking the superoperator trace on $\mathbb{C}^{M\times M}$ yields $\Tr\mathcal{L}_{+-}(t) = -iM(\Tr H_+ - \Tr H_-) - \frac{M}{2}\sum_a(\|L_{a,+}\|_F^2 + \|L_{a,-}\|_F^2 - \frac{2}{M}|\Tr L_{a,+}|^2) \le 0$ by Cauchy--Schwarz $|\Tr L_{a,\pm}|^2 \le M\|L_{a,\pm}\|_F^2$ (with pointwise equality at $t$ if and only if $L_{a,+}(t) = L_{a,-}(t) \propto I_M$, i.e., $L_a(t) \propto I_{2^n}$ since $\Tr L_{a,+}(t) = \Tr L_{a,-}(t)$). Integrating Liouville's determinant equation gives
\begin{equation}\label{eq:gksl-det}
\det\Phi_{+-}(T) \;=\; \exp\!\left(-\frac{M}{2}\int_0^T \sum_{a=1}^{m}\Bigl(\|L_{a,+}(t)\|_F^2 + \|L_{a,-}(t)\|_F^2 - \frac{2}{M}|\Tr L_{a,+}(t)|^2\Bigr)\,dt\right) \;\in\; (0,\, 1];
\end{equation}
because the integrand in Eq.~\eqref{eq:gksl-det} is nonnegative and piecewise continuous on $[0, T]$, its integral vanishes if and only if $L_a(t) \propto I_{2^n}$ holds almost everywhere on $[0, T]$ (equivalently, at every continuity point $t \in [0, T]$).

\emph{Part~(2).} If $\Spec(U\,\mathrm{C}^{n-1}Z)$ has covering arc $\Delta \ge \pi$, the distance is $2 > 2\cos(\pi/2n)$. If $\Delta < \pi$, centering at $\gamma \in \mathbb{R}$ gives an affine function $f(x) = \gamma - \sum_{j=1}^n \theta_j(1 - 2x_j)$ on $\{0,1\}^n$ with $f(x) = 2\pi m_x + \delta_x$ ($x \neq 1^n$, $m_x \in \mathbb{Z}$), $f(1^n) = (2m+1)\pi + \delta_{1^n}$ ($m \in \mathbb{Z}$), and $|\delta_x| \le \Delta/2 < \pi/2$. Applying the channel-invariant $\pi\mathbb{Z}$-gauge shift $(\theta_j, \gamma) \mapsto \bigl(\theta_j - \pi(m_{e_j} - m_{0^n}),\, \gamma - 2\pi m_{0^n} - \pi\sum_{j=1}^n (m_{e_j} - m_{0^n})\bigr)$ shifts $f(x) \mapsto f(x) - 2\pi m_{0^n} - 2\pi\sum_{j=1}^n (m_{e_j} - m_{0^n}) x_j$, preserving $\mathcal{E}_U$ and $\delta_x$ while simultaneously fixing $m_{0^n} = 0$ and $m_{e_j} = 0$ ($1 \le j \le n$). Inducting on Hamming weight $2 \le |x| \le n - 1$ ($x = y \oplus e_j \oplus e_k$, $|y| = |x| - 2$), affine vanishing $f(x) - f(y\oplus e_j) - f(y\oplus e_k) + f(y) = 0$ yields $2\pi|m_x| = |\delta_x - \delta_{y\oplus e_j} - \delta_{y\oplus e_k} + \delta_y| \le 4(\Delta/2) < 2\pi$, forcing $m_x = 0$ for all $x \neq 1^n$. Evaluating $f(1^n) - f(1^n\oplus e_1) - f(1^n\oplus e_2) + f(1^n\oplus e_1\oplus e_2) = 0$ then forces $|2m+1| = 1$, and $f(0^n) - \sum_{j=1}^n f(1^n\oplus e_j) + (n-1)f(1^n) = 0$ yields $(n-1)\pi \le 2n(\Delta/2)$, so $\|\mathcal{E}_U - \mathcal{E}_{\mathrm{C}^{n-1}Z}\|_\diamond \ge 2\sin\bigl(\frac{(n-1)\pi}{2n}\bigr) = 2\cos(\pi/2n)$, attained at $U_* = \exp(i\frac{\pi}{2n}\sum_{j=1}^n Z_j)$.

\section*{Acknowledgments, Data Availability, and AI Use Disclosure}
The author received no external funding and declares no conflict of interest. All symbolic and numerical verification scripts (Python~3, NumPy, SciPy, SymPy), automated unit tests, and the standalone Lean~4 formal proof module (\texttt{Paper01Formal.lean}) are included in the accompanying reproducibility archive. Large-language-model research and coding systems (Google Gemini / Antigravity, OpenAI ChatGPT, and OpenAI Codex) were used extensively for conjecture exploration, drafting and refining mathematical proofs and manuscript text, developing Python/NumPy/SciPy/SymPy verification scripts and the standalone Lean~4 module (\texttt{Paper01Formal.lean}), cross-checking bibliographic metadata, and generating deterministic TikZ/PGFPlots vector-plot LaTeX code (no figures were generated by image-generation models, and no AI tool is listed as an author). All computational assertions and formalized discrete algebraic lemmas are accompanied by deterministic machine-executable scripts in the reproducibility package; the human author assumes sole scientific responsibility for the final submitted manuscript upon author review and approval.

\bibliographystyle{unsrt}
\bibliography{references}

\begin{thebibliography}{10}

\bibitem{Barenco1995}
Adriano Barenco, Charles~H. Bennett, Richard Cleve, David~P. DiVincenzo, Norman
  Margolus, Peter Shor, Tycho Sleator, John~A. Smolin, and Harald Weinfurter.
\newblock Elementary gates for quantum computation.
\newblock {\em Physical Review A}, 52:3457--3467, 1995.

\bibitem{Kitaev1997}
A.~Yu. Kitaev.
\newblock Quantum computations: algorithms and error correction.
\newblock {\em Russian Mathematical Surveys}, 52(6):1191--1249, 1997.

\bibitem{Innocenti2020}
Luca Innocenti, Leonardo Banchi, Alessandro Ferraro, Sougato Bose, and Mauro
  Paternostro.
\newblock Supervised learning of time-independent {Hamiltonians} for gate
  design.
\newblock {\em New Journal of Physics}, 22(6):065001, 2020.

\bibitem{BravyiMaslovNam2022}
Sergey Bravyi, Dmitri Maslov, and Yunseong Nam.
\newblock Constant-cost implementations of {Clifford} operations and
  multiply-controlled gates using global interactions.
\newblock {\em Physical Review Letters}, 129:230501, 2022.

\bibitem{Bartlett2007RMP}
Stephen~D. Bartlett, Terry Rudolph, and Robert~W. Spekkens.
\newblock Reference frames, superselection rules, and quantum information.
\newblock {\em Reviews of Modern Physics}, 79:555--609, 2007.

\bibitem{EastinKnill2009}
Bryan Eastin and Emanuel Knill.
\newblock Restrictions on transversal encoded quantum gate sets.
\newblock {\em Physical Review Letters}, 102:110502, 2009.

\bibitem{Tajima2018PRL}
Hiroyasu Tajima, Naoto Shiraishi, and Keiji Saito.
\newblock Uncertainty relations in implementation of unitary operations.
\newblock {\em Physical Review Letters}, 121:110403, 2018.

\bibitem{Murciano2024JPhysA}
Sara Murciano, J{\'e}r{\^o}me Dubail, and Pasquale Calabrese.
\newblock More on symmetry resolved operator entanglement.
\newblock {\em Journal of Physics A: Mathematical and Theoretical},
  57(14):145002, 2024.

\bibitem{Paletta2025JPhysA}
Chiara Paletta, Urban Duh, Bal{\'a}zs Pozsgay, and Lenart Zadnik.
\newblock Integrability and charge transport in asymmetric quantum-circuit
  geometries.
\newblock {\em Journal of Physics A: Mathematical and Theoretical},
  58(27):275001, 2025.

\bibitem{Ayeni2025PRA}
Babatunde~M. Ayeni.
\newblock Efficient particle-conserving symmetric quantum circuits.
\newblock {\em Physical Review A}, 111(2):022629, 2025.

\bibitem{Mitsuhashi2025PRA}
Yosuke Mitsuhashi, Ryotaro Suzuki, Tomohiro Soejima, and Nobuyuki Yoshioka.
\newblock Characterization of randomness in quantum circuits of continuous gate
  sets.
\newblock {\em Physical Review A}, 111(5):052409, 2025.

\bibitem{Wiedmann2026JPhysA}
Marco Wiedmann and Daniel Burgarth.
\newblock Quantum speed limits from symmetries in quantum control.
\newblock {\em Journal of Physics A: Mathematical and Theoretical},
  59(6):065301, 2026.

\bibitem{Marvian2022}
Iman Marvian.
\newblock Restrictions on realizable unitary operations imposed by symmetry and
  locality.
\newblock {\em Nature Physics}, 18(3):283--289, 2022.

\bibitem{Marvian2024}
Iman Marvian.
\newblock Theory of quantum circuits with {Abelian} symmetries.
\newblock {\em Physical Review Research}, 6:043292, 2024.

\bibitem{Marvian2024PRL}
Iman Marvian, Hanqing Liu, and Austin Hulse.
\newblock Rotationally-invariant circuits: Universality with the exchange
  interaction and two ancilla qubits.
\newblock {\em Physical Review Letters}, 132:130201, 2024.

\bibitem{Hulse2024}
Austin Hulse, Hanqing Liu, and Iman Marvian.
\newblock A framework for semi-universality: Semi-universality of 3-qudit
  {$\mathrm{SU}(d)$}-invariant gates, 2024.

\bibitem{Aharonov1998}
Dorit Aharonov, Alexei Kitaev, and Noam Nisan.
\newblock Quantum circuits with mixed states.
\newblock In {\em Proceedings of the Thirtieth Annual ACM Symposium on Theory
  of Computing (STOC)}, pages 20--30, 1998.

\bibitem{Paulsen2002}
Vern Paulsen.
\newblock {\em Completely Bounded Maps and Operator Algebras}.
\newblock Cambridge University Press, Cambridge, 2002.

\bibitem{Watrous2018}
John Watrous.
\newblock {\em The Theory of Quantum Information}.
\newblock Cambridge University Press, Cambridge, 2018.

\bibitem{Wallman2016}
Joel~J. Wallman and Joseph Emerson.
\newblock Noise tailoring for scalable quantum computation via randomized
  compiling.
\newblock {\em Physical Review A}, 94(5):052325, 2016.

\bibitem{Hastings2017}
Matthew~B. Hastings.
\newblock Turning gate synthesis errors into incoherent errors.
\newblock {\em Quantum Information and Computation}, 17(5--6):488--494, 2017.

\bibitem{Campbell2017}
Earl~T. Campbell.
\newblock Shorter gate sequences for quantum computing by mixing unitaries.
\newblock {\em Physical Review A}, 95(4):042306, 2017.

\bibitem{Campbell2019}
Earl Campbell.
\newblock Random compiler for fast {Hamiltonian} simulation.
\newblock {\em Physical Review Letters}, 123(7):070503, 2019.

\bibitem{Akibue2024}
Seiseki Akibue, Go~Kato, and Seiichiro Tani.
\newblock Probabilistic unitary synthesis with optimal accuracy.
\newblock {\em ACM Transactions on Quantum Computing}, 5(3):17:1--17:27, 2024.

\bibitem{Lindblad1976}
G{\"o}ran Lindblad.
\newblock On the generators of quantum dynamical semigroups.
\newblock {\em Communications in Mathematical Physics}, 48(2):119--130, 1976.

\bibitem{BucaProsen2012}
Berislav Bu{\v{c}}a and Toma{\v{z}} Prosen.
\newblock A note on symmetry reductions of the {Lindblad} equation: transport
  in constrained open spin chains.
\newblock {\em New Journal of Physics}, 14:073007, 2012.

\bibitem{VanLuijk2024JPhysA}
Lauritz van Luijk, Niklas Galke, Alexander Hahn, and Daniel Burgarth.
\newblock Error bounds for {Lie} group representations in quantum mechanics.
\newblock {\em Journal of Physics A: Mathematical and Theoretical},
  57(10):105301, 2024.

\bibitem{Hahn2025JPhysA}
Alexander Hahn, Kazuya Yuasa, and Daniel Burgarth.
\newblock Bath dynamical decoupling with a quantum channel.
\newblock {\em Journal of Physics A: Mathematical and Theoretical},
  58(4):045305, 2025.

\bibitem{Chen2023PRX}
Chi-Fang Chen, Hsin-Yuan Huang, Richard Kueng, and Joel~A. Tropp.
\newblock Concentration for random product formulas.
\newblock {\em PRX Quantum}, 2:040305, 2021.

\bibitem{WangZhao2026PRA}
Yue Wang and Qi~Zhao.
\newblock Randomization accelerating series-truncated quantum algorithms.
\newblock {\em Physical Review A}, 113(4):042423, 2026.

\bibitem{Yang2022JPhysA}
Yuxiang Yang, Renato Renner, and Giulio Chiribella.
\newblock Energy requirement for implementing unitary gates on energy-unbounded
  systems.
\newblock {\em Journal of Physics A: Mathematical and Theoretical},
  55(49):494003, 2022.

\bibitem{TerhalDiVincenzo2002}
Barbara~M. Terhal and David~P. DiVincenzo.
\newblock Classical simulation of noninteracting-fermion quantum circuits.
\newblock {\em Physical Review A}, 65(3):032325, 2002.

\bibitem{Fukai2025JPhysA}
Kohei Fukai and Bal{\'a}zs Pozsgay.
\newblock Quantum circuits with free fermions in disguise.
\newblock {\em Journal of Physics A: Mathematical and Theoretical},
  58(17):175202, 2025.

\bibitem{Pereira2021JPhysA}
Jason~L. Pereira, Leonardo Banchi, and Stefano Pirandola.
\newblock Characterising port-based teleportation as universal simulator of
  qubit channels.
\newblock {\em Journal of Physics A: Mathematical and Theoretical},
  54(20):205301, 2021.

\end{thebibliography}
\end{document}